\documentclass[aps, prd, showpacs, preprintnumbers, floatfix,nofootinbib,longbibliography,superscriptaddress,reprint]{revtex4-2}
\usepackage{graphicx}
\usepackage{dcolumn}
\usepackage{bm}
\usepackage{hyperref}
\usepackage[dvipsnames]{xcolor}
\usepackage{acronym}
\usepackage{physics}
\usepackage{mathtools}
\usepackage{longtable}
\usepackage{booktabs}
\usepackage{multirow}
\usepackage{placeins}
\usepackage{float}
\usepackage{orcidlink}
\usepackage{ifthen}
\usepackage{etoolbox}
\usepackage{siunitx}
\usepackage[normalem]{ulem}
\usepackage{amssymb}

\newcommand{\tabref}[1]{Tab.~\ref{#1}}
\renewcommand{\eqref}[1]{Eq.~(\ref{#1})}

\newcommand{\figref}[1]{Fig.~\ref{#1}}

\newcommand{\secref}[1]{Sec.~\ref{#1}}

\newcommand{\calP}{\mathcal{P}}

\newcommand{\phat}{\hat{\calP}}

\begin{document}

\title{Directional Search for Persistent Gravitational Waves: Updated Results from the Fourth Observing Run of the LIGO-Virgo-KAGRA Collaboration Using Data from April 2024 to April 2025}

\author{A.~G.~Abac\,\orcidlink{0000-0003-4786-2698}}
\affiliation{Max Planck Institute for Gravitational Physics (Albert Einstein Institute), D-14476 Potsdam, Germany}
\author{A.~Abe}
\affiliation{Department of Physics, Graduate School of Science, Osaka Metropolitan University, 3-3-138 Sugimoto-cho, Sumiyoshi-ku, Osaka City, Osaka 558-8585, Japan  }
\author{I.~Abouelfettouh}
\affiliation{LIGO Hanford Observatory, Richland, WA 99352, USA}
\author{F.~Acernese}
\affiliation{Dipartimento di Fisica ``E.R. Caianiello'', Universit\`a di Salerno, I-84084 Fisciano, Salerno, Italy}
\affiliation{INFN, Sezione di Napoli, I-80126 Napoli, Italy}
\author{K.~Ackley\,\orcidlink{0000-0002-8648-0767}}
\affiliation{University of Warwick, Coventry CV4 7AL, United Kingdom}
\author{A.~Adam}
\affiliation{OzGrav, University of Western Australia, Crawley, Western Australia 6009, Australia}
\author{S.~Adhicary\,\orcidlink{0009-0004-2101-5428}}
\affiliation{The Pennsylvania State University, University Park, PA 16802, USA}
\author{D.~Adhikari}
\affiliation{Max Planck Institute for Gravitational Physics (Albert Einstein Institute), D-30167 Hannover, Germany}
\affiliation{Leibniz Universit\"{a}t Hannover, D-30167 Hannover, Germany}
\author{R.~X.~Adhikari\,\orcidlink{0000-0002-5731-5076}}
\affiliation{LIGO Laboratory, California Institute of Technology, Pasadena, CA 91125, USA}
\author{V.~K.~Adkins}
\affiliation{Louisiana State University, Baton Rouge, LA 70803, USA}
% ...

\collaboration{The LIGO Scientific Collaboration, the Virgo Collaboration, and the KAGRA Collaboration}


\begin{abstract}
We present results from directional searches for astrophysical and cosmological gravitational-wave backgrounds (GWBs), as well as continuous-wave emitters, using data from the first observing run through April 1, 2025, during the fourth observing run of the LIGO-Virgo-KAGRA (LVK) Collaborations.
We apply gravitational-wave radiometer techniques to generate skymaps and search for both narrowband and broadband persistent gravitational-wave sources. Additionally, we use spherical harmonic decomposition to probe spatially extended sources. The GWB also carries anisotropies that can arise from source distributions or propagation effects and may correlate with existing tracers of large-scale structure. For the first time, we include searches for GWB-Electromagnetic correlations in the LVK Collaboration analysis.
No evidence of persistent gravitational-wave signals is found, and we update the constraints on such emissions. For narrowband point sources, our sensitivity to the effective strain amplitude lies in the range $(2.58\text{--}173.97)\times10^{-26}$ across all sky and frequency range $(20\text{--}160)$ Hz. For targeted sources---Scorpius X-1, SN 1987A, the Galactic Center, Terzan 5, and NGC 6397---we constrain the strain amplitude with best limits ranging from $5.9\times10^{-26}$ to $7.4\times10^{-26}$, improving on previous searches by a factor of 2 to 2.5 on average. Of this improvement, the increased statistics contribute a factor of $\sim$1.3 across all frequencies, while the new method contributes a factor of $\sim$1.8 at low frequencies and is negligible at high frequencies. For persistent broadband sources, we constrain the gravitational-wave flux $F_{\alpha, \hat{n}}^{95\%, \mathrm{UL}}(25\, \mathrm{Hz}) < (0.006\text{--}3.4)\times 10^{-8}\, \mathrm{erg\, cm^{-2}\, s^{-1}\, Hz^{-1}}$, depending on the sky direction $\hat{n}$ and spectral index $\alpha=0,\,2/3,\,3$. Finally, for extended sources, we place upper limits on the energy density angular power spectrum $C_\ell^{1/2} < (4.9\text{--}12)\times 10^{-10} \,\mathrm{sr}^{-1}$, and on the GWB-galaxy counts angular power spectrum $C_\ell^{\mathrm{GMB-GC}} < (1.8\text{--}94) \times 10^{-11} \,\mathrm{sr}^{-2}$.
\end{abstract}

\maketitle

\acrodef{LSC}[LSC]{LIGO Scientific Collaboration}
\acrodef{LVC}[LVC]{LIGO Scientific and Virgo Collaborations}
\acrodef{LVK}[LVK]{LIGO-Virgo-KAGRA}
\acrodef{aLIGO}{Advanced Laser Interferometer Gravitational-Wave Observatory}
\acrodef{aVirgo}{Advanced Virgo}
\acrodef{LIGO}[LIGO]{Laser Interferometer Gravitational-Wave Observatory}
\acrodef{IFO}[IFO]{interferometer}
\acrodef{LHO}[LHO]{LIGO-Hanford}
\acrodef{LLO}[LLO]{LIGO-Livingston}
\acrodef{O2}[O2]{second observing run}
\acrodef{O1}[O1]{first observing run}
\acrodef{O3}[O3]{third observing run}
\acrodef{O3a}[O3a]{first half of the third observing run}
\acrodef{O3b}[O3b]{second half of the third observing run}
\acrodef{O4}[O4]{fourth observing run}
\acrodef{O4a}[O4a]{the first portion of the fourth observing run}
\acrodef{O4b}[O4b]{the second portion of the fourth observing run}
\acrodef{O4c1}[O4c1]{the early third portion of the fourth observing run}

\acrodef{BH}[BH]{black hole}
\acrodef{BBH}[BBH]{binary black hole}
\acrodef{BNS}[BNS]{binary neutron star}
\acrodef{IMBH}[IMBH]{intermediate-mass black hole}
\acrodef{NS}[NS]{neutron star}
\acrodef{BHNS}[BHNS]{black hole--neutron star binaries}
\acrodef{NSBH}[NSBH]{neutron star--black hole binary}
\acrodef{PBH}[PBH]{primordial black hole binaries}
\acrodef{CBC}[CBC]{compact binary coalescence}
\acrodef{GW}[GW]{gravitational wave}
\acrodef{CGW}[CGW]{continuous gravitational wave}
\acrodef{CW}[CW]{continuous waves}
\acrodef{GWH}[GW]{gravitational-wave}
\acrodef{GWB}[GWB]{gravitational-wave background}
\acrodef{UL}[UL]{upper limit}
\acrodef{EM}[EM]{electromagnetic}
\acrodef{SVD}[SVD]{singular value decomposition}

\acrodef{CWB}[cWB]{coherent WaveBurst}

\acrodef{SNR}[SNR]{signal-to-noise ratio}
\acrodef{FAR}[FAR]{false alarm rate}
\acrodef{IFAR}[IFAR]{inverse false alarm rate}
\acrodef{FAP}[FAP]{false alarm probability}
\acrodef{PSD}[PSD]{power spectral density}
\acrodef{CSD}[CSD]{cross spectral density}

\acrodef{GR}[GR]{general relativity}
\acrodef{NR}[NR]{numerical relativity}
\acrodef{PN}[PN]{post-Newtonian}
\acrodef{EOB}[EOB]{effective-one-body}
\acrodef{ROM}[ROM]{reduced-order model}
\acrodef{IMR}[IMR]{inspiral--merger--ringdown}
\acrodef{CMB}[CMB]{Cosmic Microwave Background}
\acrodef{GC}[GC]{galaxy counts}

\acrodef{PDF}[PDF]{probability density function}
\acrodef{PE}[PE]{parameter estimation}
\acrodef{CL}[CL]{credible level}

\acrodef{KLD}[KLD]{Kullback--Leibler divergence}
\acrodef{JSD}[JSD]{Jensen--Shannon divergence}

\acrodef{BPL}[BPL]{broken power law}
\acrodef{PL}[PL]{power law}
\acrodef{RSS}[RSS]{residual sum of squares}
\acrodef{ORF}[ORF]{overlap reduction function}
\acrodef{PTA}[PTA]{pulsar timing array}
\acrodef{SDSS}[SDSS]{Sloan Digital Sky Survey}

\acrodef{ASAF}[ASAF]{all-sky-all-frequency}
\acrodef{BBR}[BBR]{broadband radiometer}
\acrodef{NBR}[NBR]{narrowband radiometer}
\acrodef{SPH}[SPH]{spherical harmonics}
\acrodef{SHD}[SHD]{spherical harmonic decomposition}

\acrodef{SFT}[SFT]{short Fourier transform}

\acrodef{LMXB}[LMXB]{low mass X-ray binary}

\newcommand{\PN}[0]{\ac{PN}\xspace}
\newcommand{\BBH}[0]{\ac{BBH}\xspace}
\newcommand{\BNS}[0]{\ac{BNS}\xspace}
\newcommand{\BH}[0]{\ac{BH}\xspace}
\newcommand{\NR}[0]{\ac{NR}\xspace}
\newcommand{\SNR}[0]{\ac{SNR}\xspace}
\newcommand{\aLIGO}[0]{\ac{aLIGO}\xspace}
\newcommand{\PE}[0]{\ac{PE}\xspace}
\newcommand{\IMR}[0]{\ac{IMR}\xspace}
\newcommand{\PDF}[0]{\ac{PDF}\xspace}
\newcommand{\GR}[0]{\ac{GR}\xspace}
\newcommand{\PSD}[0]{\ac{PSD}\xspace}
\newcommand{\EOS}[0]{\ac{EOS}\xspace}
\newcommand{\LVC}[0]{\ac{LVC}\xspace}

\newcommand{\pystoch}{\texttt{PyStoch}}
\newcommand{\pygwb}{\tt{pyGWB}\xspace}

\newcommand{\PYTHON}{\texttt{Python}\xspace}
\newcommand{\NUMPY}{\texttt{NumPy}\xspace}
\newcommand{\SCIPY}{\texttt{SciPy}\xspace}
\newcommand{\PLT}{\texttt{Matplotlib}\xspace}
\newcommand{\SEABORN}{\texttt{seaborn}\xspace}
\newcommand{\GWPY}{\texttt{GWpy}\xspace}
\newcommand{\DYNESTY}{\texttt{Dynesty}\xspace}

\section{Introduction}
\label{sec:introduction}
The \ac{LVK} Collaboration has set progressively improved \acp{UL} on both isotropic and anisotropic components of the \ac{GWB} energy density~\cite{LIGOScientific:2025bkz,LIGOScientific:2007gwp,LIGOScientific:2011kvu, LIGOScientific:2016jlg, LIGOScientific:2019vic, KAGRA:2021kbb, LIGOScientific:2016nwa,LIGOScientific:2019gaw,KAGRA:2021mth,KAGRA:2021rmt}. 
To look for \ac{GWB} anisotropies, the \ac{LVK} Collaboration performs directional searches using a \ac{GW}-radiometer algorithm to generate skymaps and a spherical-harmonic decomposition to compute angular power spectra \cite{Ballmer:2005uw, Mitra:2007mc, PhysRevD.80.122002}.
These tools can be used to identify cosmological, astrophysical, or local anisotropies. 
The \ac{GWB} also carries anisotropies that can originate from either source distributions or propagation processes. Regardless of their astrophysical or cosmological origin, these signals will exhibit significant correlations with other existing cosmological tracers, such as the \ac{CMB}, gravitational lensing, \ac{GC}, or other large-scale structures. The detection sensitivity to these anisotropies can benefit from these potential cross-correlations as shown in previous studies \cite{Cusin_2017, Cusin_2019, Yang_2020, Yang_2023}. For the first time, we include correlation studies of the GWB with \ac{EM} tracers of structure in the universe in the \ac{LVK} Collaboration directional search paper. In addition, the \ac{GW} radiometer algorithm designed to search for \ac{GWB} is also well suited to look for other types of persistent GW sources, including \ac{CW} sources. 

In this paper, we update the results from \cite{LIGOScientific:2025bkz} for all four analyses: the \ac{ASAF} radiometer~\cite{KAGRA:2021rmt,LIGOScientific:2025bkz}, the targeted \ac{NBR}, the \ac{BBR}, and the \ac{SPH} search, performed on the \ac{LVK} Collaboration observational data from the \ac{O1}, \ac{O2}, \ac{O3}, \ac{O4a}, \ac{O4b}, and \ac{O4c1}. These analyses benefit from the additional data collected by 
the global network of \ac{GW} detectors. Despite this progress, we do not find evidence for such
sources in any of the four analyses and therefore set \acp{UL} on the \ac{GW} emission depending on specific sky directions or angular scales. 

The paper is organized as follows. In \secref{sec:methods}, we briefly review the search methodologies, which we have extensively illustrated in \cite{LIGOScientific:2025bkz}. In \secref{sec:data-quality}, we describe the additional data and data quality measures we include in this work. In \secref{sec:Results}, we present results from the \ac{ASAF} radiometer search, the targeted \ac{NBR} search, the \ac{BBR} search, the \ac{SPH} search for extended sources, and the \ac{GWB}-EM correlation study. Finally, in \secref{sec:conclusion}, we summarize our findings and outline prospects for future searches. We note that this paper has a companion \cite{LIGOScientific:2026mjf}, focusing on updated results from the isotropic \ac{GWB} search \cite{O4a_ISO}.
\section{Methods}
\label{sec:methods}
Fundamentally, the searches presented here are based on cross-correlation techniques that exploit the direction-dependent geometric time delays between spatially-separated detectors, together with the principles of aperture synthesis, to extract directional information~\cite{Ballmer:2005uw,Mitra:2007mc} In each search, the \ac{GW} power of a persistent signal is estimated by cross-correlating data from multiple detectors and  projecting resulting power onto an appropriate sky basis. The corresponding weighting functions or filters are chosen according to the expected signal morphology, allowing analyses to accommodate both narrowband and broadband spectral emission, as well as spatially localized and extended sources.

\subsection{All-sky-all-frequency radiometer search}\label{sec:ASAF_methods}
As an unmodeled and blind search, the \ac{ASAF} radiometer search is sensitive to persistent, narrowband \ac{GW} signals originating from point-like sources. Potential astrophysical targets include neutron stars having non-axisymmetric deformations in isolated or binary systems, glitching neutron stars, exotic objects such as black holes with boson clouds, and unresolved population of these objects that contribute collectively within a frequency bin and from a given sky direction. This search is conducted by scanning the frequency range from 20 to 1726 Hz with a resolution of 1/32 Hz, and by employing a pixel-based approach using a \texttt{HEALPix}~\cite{Gorski:2004by,Zonca2019} grid with $N_{\rm side}=16$. The search methodology follows that described in~\cite{KAGRA:2021rmt,LIGOScientific:2025bkz}.

For each frequency--sky-pixel pair, we estimate the \ac{GW} power, $\mathcal{P}(f,\hat{\Omega})$, together with its associated uncertainty. The power estimates are used to construct a detection statistic, \ac{SNR} that quantifies the significance of the measured cross-correlated power relative to the expected detector noise~\cite{KAGRA:2021rmt,LIGOScientific:2025bkz}.

The estimator of the \ac{GW} power and the optimal filter is derived under the assumption that the Fourier-domain strain coefficients can be treated as statistically Gaussian, as expected for stochastic signals with random phases~\cite{KAGRA:2021rmt}. Nevertheless, the same statistic can also be related to deterministic \ac{GW} signals~\cite{Dhurandhar:2011qe}. A principal requirement of the search is that the signal power remain confined to a 1/32 Hz frequency bin over the relevant observation period. For deterministic signals, this requirement translates into a constraint on the allowed frequency evolution of the source and bound on the frequency derivative depends on the time span over which the data is integrated. The upper bound on first frequency derivative for during O4b--O4c1 
and O1--O4c1 are derived to be $\sim 10^{-9}$ and $\sim 10^{-10}$ Hz/s, respectively.

In the absence of statistically significant detection, we place upper limits on the effective \ac{GW} amplitude, $h_{\rm eff}$~\cite{KAGRA:2021rmt,LIGOScientific:2025bkz}. For a deterministic source, this effective amplitude incorporates both the intrinsic strain amplitude, $h_0$ and inclination of the source relative to the line of sight~\cite{messenger2010understanding,Messenger:2015tga}.

\subsection{Targeted-narrowband radiometer search}
\label{sec:nbr_methods}


The radiometer algorithm is applied in a pixel-based framework to target five astrophysically motivated sky locations: Scorpius X-1, the Galactic Center, SN 1987A, as well as the globular clusters Terzan 5 and NGC 6397. These sources span a range of environments and are plausible hosts of \ac{CW} emission~\cite{Riles:2022wwz}\footnote{More details on the choice of the globular clusters can be found in the Appendix of \cite{LIGOScientific:2025bkz}}. The methodology follows that described in \cite{LIGOScientific:2025bkz}, where a running average over $N$ neighboring frequency bins is used to account for signal spreading due to Doppler modulation and intrinsic source evolution, yielding a power spectrum at fixed resolution $\delta f$ that incorporates these effects. 

In the past, a fixed $N$ was chosen for all the sources to compensate the maximum Earth Doppler spread expected for the target's ecliptic latitude, except Scorpius X-1 which needed a modeled bin combination due to its binary nature. The modeled bin combination reproduces a frequency-dependent $N$ according to the expected frequency spread of the source analyzed.

For this search, we adopted a modeled bin combination also for the other sources, resulting in an increased $N$ that compensates for the Earth's Doppler spread on a frequency-by-frequency basis. For the SN 1987A neutron star we set a fixed $N=1$, i.e. we perform a first-neighbours combination to compensate bin edge leakage, since the star's proximity to the ecliptic poles does not produce any change with the frequency resolution used. For the Galactic Center and the globular clusters analyzed (Terzan 5, NGC 6397), this method increases the possibility of missing sources with large frequency variation, given the unknown nature of the objects hosted by the targets. On the other hand, it prevents overcompensation of the Earth's Doppler modulation, which would lead to a loss of signal power at low frequencies.

As in the ASAF search, the targeted narrowband search aims to be unmodeled with every unknown parameter. That means that we compensate for the Doppler effect of the target sky position and for the known binary parameters of Scorpius X-1, but we do not state any hypothesis on the intrinsic source spin frequency and frequency variation. Considering a time of observation spanning from O1 to the end of O4c1 of roughly 9.5 years, this implies that a frequency bin of $1/32$ Hz covers a spindown, at the first order of approximation, of $\sim10^{-10}$ Hz/s. Being SN 1987A a young source, an extended analysis has to be carried out to consider larger frequency drift over several years of observation. For O4a, a single-run analysis has been released in~\cite{LIGOScientific:2026bxu}. The Scorpius X-1 binary orbital parameters, taken from updated ephemeris in~\cite{Wang:2018eif,Killestein:2023bxd}, are: orbital period $P_{\rm orb} = 68023.86\:s$, time of ascending node $T_{\rm asc} = 897753994$ GPS s, projected semi-major axis $a_x \sin i = 2.35$ ls (light-seconds), while the orbital eccentricity has been set to 0.
\subsection{Broadband radiometer search}
\label{sec:BBR_methods}
The BBR search targets \ac{GWB} energy density from point-like persistent sources across the sky. Such a signal exhibits stochasticity in the phase evolution of the signal due to a large number of sources. The search methodology is the same as that described in \cite{LIGOScientific:2025bkz}, which we briefly summarize. We apply \ac{GW} radiometry as in ASAF search, while further assuming the point-like \ac{GWB} sources are broadband in frequency. The search targets \ac{GWB}s with angular power spectral density $\mathcal{P}(f,\,\hat{n}) = \bar{H}(f)\mathcal{P}(\hat{n})$, where $\bar{H}(f)$ is the spectral shape of the \ac{GWB} such that $\bar{H}(f_{\rm ref}) = 1$ at the reference frequency $f_{\rm ref} = 25\, \mathrm{Hz}$ and $\mathcal{P}(\hat{n})$ is an angular-dependent factor. We model $\bar{H}(f)$ as a power law in frequency, characterized by a spectral index $\alpha$, and we consider three different \ac{GWB} power-law models: $\alpha = 0$, consistent with a cosmological GWB from slow-roll inflation or cosmic strings \cite{Caprini-Figueroa:2018mtu}; $\alpha = 2/3$, compatible with an astrophysical \ac{GWB} from \acp{CBC} \cite{Regimbau:2011rp}; and $\alpha =3$, corresponding to a flat strain power spectrum~\cite{Allen:1997ad}. For each model, we evaluate the maximum-likelihood estimator \cite{Ain:2018zvo, sgwb_unified_treatment} $\hat{\mathcal{P}}(f_{\rm ref}, \hat{n}) =  \hat{\mathcal{P}}_{\alpha,\hat{n}}$, and we convert the results into units of the \ac{GW} energy flux spectrum, $\hat{\mathcal{F}}_{\alpha, \hat{n}}(f_{\rm ref})$. 

\subsection{Spherical harmonics search}
\label{sec:sph_methods}
The SPH analysis aims to search for a spatially extended distribution of anisotropies with a broad-band spectrum. The \ac{SPH} basis $Y_{\ell m}(\hat{n})$ is adopted instead of the pixel basis used by previous radiometer analyses, which was more suitable for point sources.
As discussed in~\cite{LIGOScientific:2025bkz}, we follow a similar formalism 
to derive the clean map on the \ac{SPH} basis, i.e., $\phat_{\ell m}$.
To interpret the extended anisotropies of the \acp{GWB} under the assumption of statistical isotropy, we further estimate the angular power of $\phat_{\ell m}$.
In this paper, in particular, we adopt the \textit{cross}-$\hat{C}_\ell$ estimator~\cite{PhysRevD.109.103535}, 
which is shown to be free from the shot-noise-dominated nature of the signal by
cross-correlating $n$ distinct clean maps derived from $n$ subsets of data. We also compute the \textit{auto}-$\hat{C}_\ell$ estimator which was used in previous LVK analyses~\cite{LIGOScientific:2016nwa,LIGOScientific:2019gaw,KAGRA:2021mth}.
As thoroughly discussed in~\cite{LIGOScientific:2025bkz}, given the observed $\phat_{\ell m}$ estimator, we evaluate its $p$-values for each \ac{SPH} model and power-law spectrum model by simulating Monte Carlo samples of the $\phat_{\ell m}$ estimator. If the derived significance does not meet the 5\% threshold, the simulated samples allow us to place \acp{UL} on the angular power spectrum.

Cross-correlating the \ac{GWB} with EM tracers of structure in the universe provides an indirect way to search for the anisotropic \ac{GWB} \cite{Cusin_2017, Cusin_2019, Yang_2020, Yang_2023}. Different EM tracers, such as GC surveys, gravitational weak lensing, and the CMB, probe different astrophysical and cosmological processes that could generate the GWB, so the choice of tracer determines which sources of GWB the search is sensitive to \cite{Cusin_2017, Cusin_2019, Yang_2020, Yang_2023}.

For the first LVK Collaboration implementation of this search, we cross-correlate the anisotropic \ac{GWB} with \ac{GC} surveys, which probe the astrophysical processes most likely to be sources of the \ac{GWB} in the LVK frequency band (e.g. stellar mass \ac{CBC}s expected to be located in galaxies). 
From this choice of EM tracer, we set the spectral index to $\alpha=2/3$, the standard power-law index for a \ac{GWB} from \ac{CBC}s \cite{PhysRevD.80.122002, LIGOScientific:2025bkz},  for estimating the \ac{GWB} spherical harmonic coefficients, $\hat{\mathcal{P}}_{\ell m}$.

We obtain the \ac{GC} sky map in the pixel basis from the \ac{SDSS} \cite{eBOSS:2019dcv} and decompose the sky map in the spherical harmonic basis to get the \ac{GC} spherical harmonic coefficients with elements $\hat{b}_{\ell m}$.
The \ac{GC} sky map is a partial sky map with $\sim 20\%$ sky coverage. We correct for this by scaling the $\hat{b}_{\ell m}$’s by the fraction of the sky that is covered by the survey, $r_{\rm{sky}}$.

\begin{widetext}
We combine $\hat{b}_{\ell m}$ with $\hat{\mathcal{P}}_{\ell m}$ to estimate the angular power spectrum of the \ac{GWB} -\ac{GC} cross-correlation:
\begin{equation}\label{eqn:Cl_gw-gc}
     \hat{C}_\ell^{\rm GWGC} = \left(\frac{2\pi^2f^3_{\rm ref}}{3H^2_0}\right)\frac{1}{(2\ell +1)r_{\rm sky}} \sum_{m=-\ell}^\ell   \hat{\mathcal{P}}_{\ell m} ^*\hat{b}_{\ell m}
\end{equation}
with $f_{\rm ref}$ being the reference frequency set to 25 Hz and $H_0$ as the Hubble constant.

Currently, the \ac{SNR} for \ac{GWB} anisotropy is much lower than that obtained from \ac{GC} surveys (\textless 1 vs $\sim 10^3$, respectively) \cite{eBOSS:2019dcv}.
Thus, the $\hat{b}_{\ell m}$'s have a negligible contribution to the \ac{GWB}-\ac{GC} cross-power noise, allowing us to derive a covariance matrix for the \ac{GWB}-\ac{GC} cross-power from the inverse regularized Fisher matrix and the $\hat{b}_{\ell m}$'s:
\begin{equation}\label{eqn:KFisherClean}
    	(K_C)_{\ell,\ell'} =  \left(\frac{2\pi^2f^3_{\rm ref}}{3H^2_0}\right)^2\frac{1}{r_{\rm sky}^2(2\ell +1)(2\ell'+1)} \sum_{m,m'}  \hat{b}_{\ell m}^* \left( \Gamma_R^{-1} \Gamma \Gamma_R^{-1} \right)_{\ell m, \ell'm'} \hat{b}_{\ell'm'}
\end{equation}
where $\Gamma$ is the Fisher information matrix and the subscript $R$ indicates regularization. 
\end{widetext}
We used \ac{SVD} regularization, choosing a minimum eigenvalue threshold as 10\% that of the largest eigenvalue and replacing all values below the threshold with the threshold value.
In the absence of a detection, using \eqref{eqn:KFisherClean}, one can calculate the 95\% confidence interval from which we set our \ac{GWB}-\ac{GC} cross-power upper limits.

\section{Data and Data Quality}
\label{sec:data-quality}
In this section, we describe the data and data quality checks of the strain data from the LIGO Hanford (LHO) and LIGO Livingston (LLO) detectors during O4b--O4c1. These data are combined with those from previous observing runs (O1--O4a) to produce the updated results presented in this paper. Further details on detector performance and commissioning activities during O4b--O4c1 can be found in \cite{O4bc1-DetChar}.

Although Virgo also collected data during O4b--O4c1, this analysis is restricted to the LHO-LLO baseline. Given the current Virgo noise level, its inclusion provides only marginal sensitivity improvements, while introducing additional complexity associated with baseline-dependent systematics.

The O4b observation period started at 17:00 UTC on April 10, 2024, and ended at 17:00 UTC on January 28, 2025. The O4c1 observation period began immediately thereafter, spanning from 17:00 UTC on January 28, 2025, to 15:00 UTC on April 1, 2025, when a scheduled break for maintenance and commissioning work started. The total O4b--O4c1 coincident observation time for the Hanford–Livingston (HL) baseline was 140.99 days prior to the application of data-quality cuts.

We apply a series of data-quality cuts in both the time and frequency domains, as described in detail in \cite{O4bc1-DetChar,LIGOScientific:2026mjf}. In the time domain, we follow these procedures by removing data taken while a detector was operating outside nominal conditions, and 
discarding segments exhibiting broadband non-stationarities \cite{LIGOScientific:2025bkz}.

Among the changes in notch list generation highlighted in \cite{LIGOScientific:2026mjf}, we identified a class of notches targeting spectral features with significant temporal variability, designed to capture noise artifacts whose central frequencies drift over time and are therefore difficult to identify from time-averaged spectra alone. The inclusion of these notches reduces the usable frequency bandwidth, with the most significant impact occurring in the 400–600 Hz range. This yields two distinct notch lists: one for the O4a dataset, differing from that reported in \cite{LIGOScientific:2026mjf}, and one for the O4b--O4c1 dataset. Accordingly, the O1–O4a results reported in this paper are updated to account for the stricter notch list. Not all analyses are equally sensitive to contamination in the 400–600 Hz band, and where applicable, we specify which notch list is used for each analysis.

\section{Results}
\label{sec:Results}
All four flagship analyses use data from \ac{O1}--O4c1 of the LIGO and Virgo detectors~\cite{Advanced_LIGO_LIGOScientific:2014pky, Abbott:2016xvh, Nuttall:2015dqa,LIGOScientific:2017tza,LSC:2018vzm,LIGOScientific:2018kdd, Davis:2018yrz,aLIGO:2020wna,Tse:2019wcy,LIGO:2021ppb, Sun:2020wke,advanced_Virgo_VIRGO:2014yos,Virgo:2019juy, Virgo:2022ysc,Virgo:2022kwz,LIGO:2024kkz, Capote:2024rmo, LIGOO4Detector:2023wmz, membersoftheLIGOScientific:2024elc}, preprocessed following the procedure described in \cite{LIGOScientific:2026mjf}. This includes standard time- and frequency-domain data-quality cuts, as well as the computation of the \ac{CSD} from 192-second \ac{SFT} segments at $\Delta f = 1/32$ Hz. To reduce computational cost, the data are folded over a sidereal day~\cite{Ain:2015lea,Thrane:2015aua}. Folded datasets for all runs up to O4b--O4c1 are analyzed using the {\pystoch} package~\cite{Ain:2018zvo,Suresh:2020khz}; further details are provided in \cite{LIGOScientific:2025bkz}.

\subsection{All-sky-all-frequency radiometer search}
\begin{table*}
\begin{tabular}{c@{\hspace{12pt}}|c@{\hspace{12pt}}|c@{\hspace{12pt}}|c@{\hspace{12pt}}|c@{\hspace{12pt}}|c}
\toprule
Run &~~Vetoed-Frequency~~& Range&~~Median~~&~~Median~~&~~Median (Mean) Ratio~~\\
 &~~Fraction (\%)~~&~~($\times 10^{-26}$)~~&~~($\times 10^{-26}$)~~&~~Common $f$ ($\times 10^{-26}$)~~&~~$\frac{\mathrm{O1-O4a}}{\mathrm{Run}}$  \\
\midrule
O4b--O4c1  & 6.3 & 3.18 - 183.04 & 8.31 & 8.56     & 0.97 (1.09)  \\
O1--\ac{O4a}~\cite{LIGOScientific:2025bkz}  & 0.4 & 2.94 - 845.68& 8.41 & 8.27     & 1 (1)   \\
O1--O4c1  & 0.4 & 2.58 - 173.97& 7.06 & 6.91     & 1.2  (1.25) \\
\bottomrule
\end{tabular}
\caption{Bayesian sensitivity estimates of the effective strain amplitude $h_{\rm eff}$ for the O4b--O4c1, O1--\ac{O4a}, and the combined O1--O4c1 datasets, along with corresponding notch frequency fractions, sensitivity ranges and median (mean) sensitivities.}
\label{tab:ASAF_UL_woDoppler}
\end{table*}

\begin{figure*}
    \centering
    \begin{minipage}{0.48\textwidth}
    \includegraphics[scale=0.5]{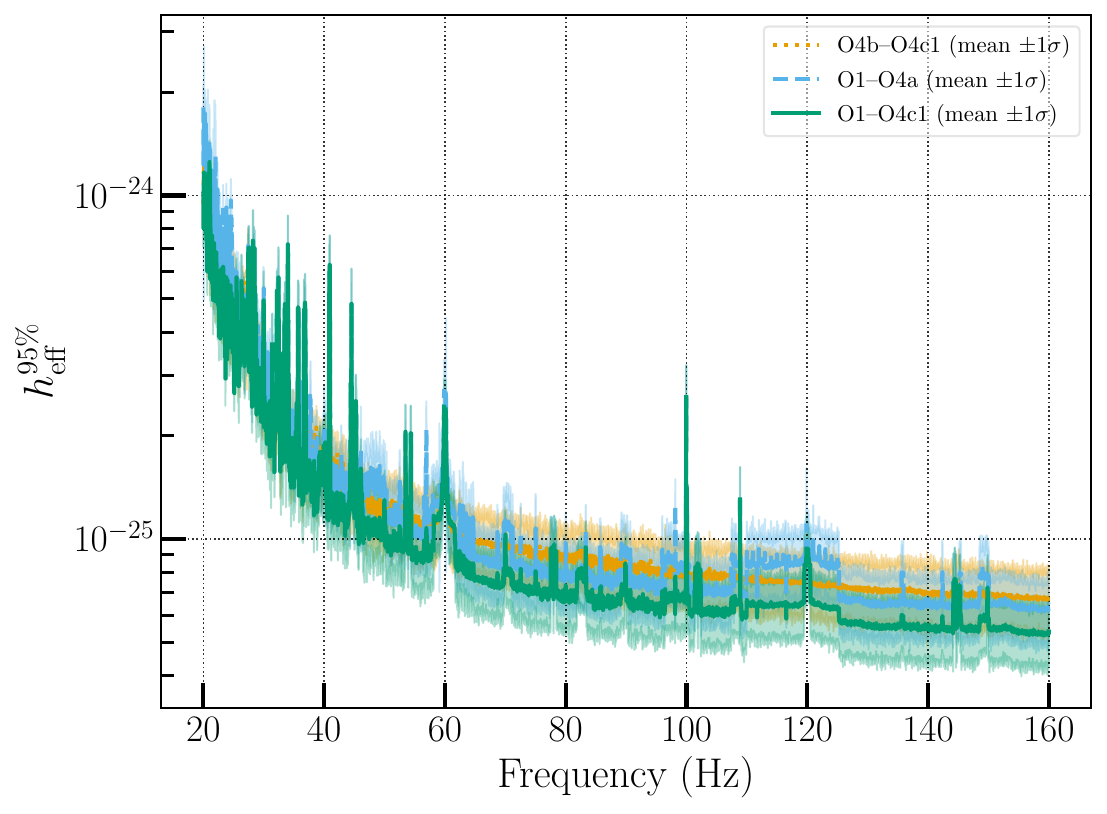}
    \end{minipage}   ~~~
   \begin{minipage}{0.48\textwidth}
        \includegraphics[scale=0.25]{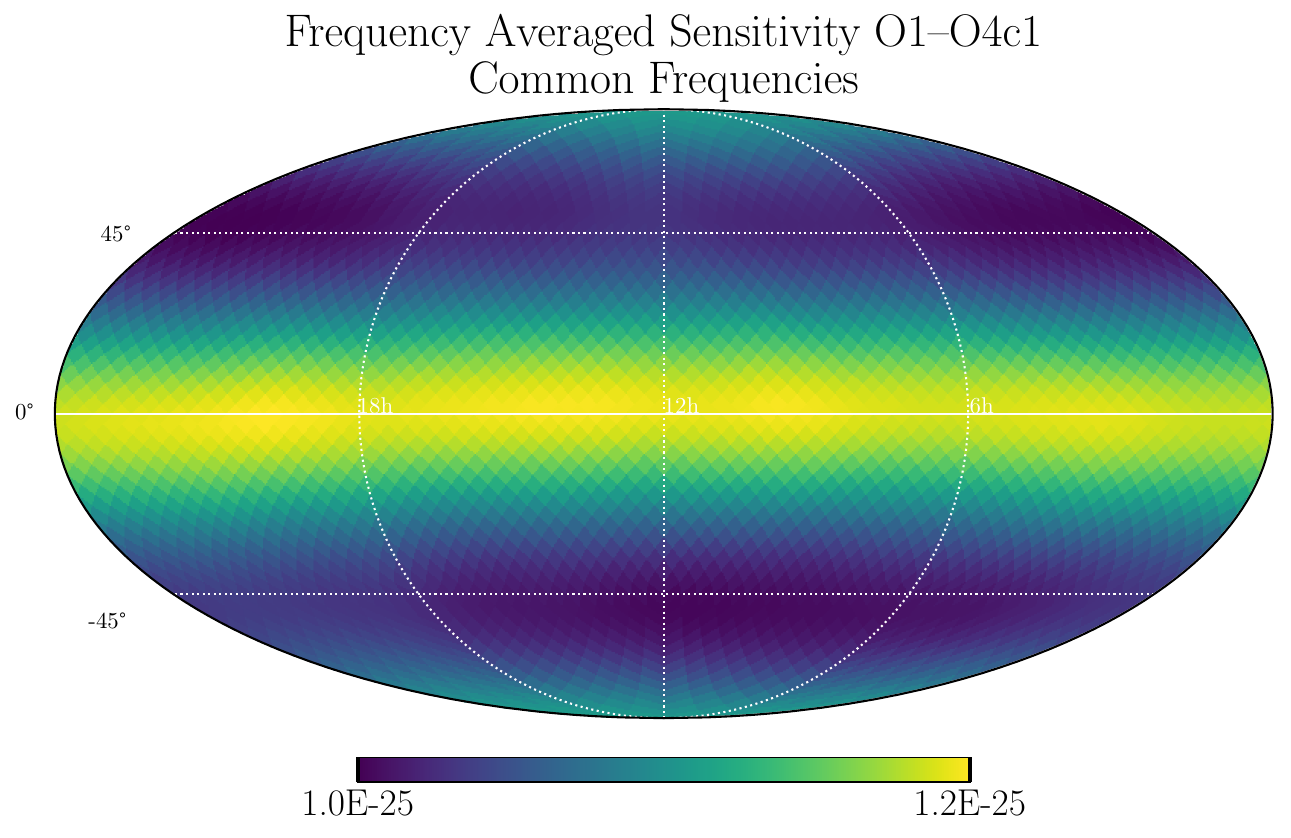}\\
   \includegraphics[scale=0.25]{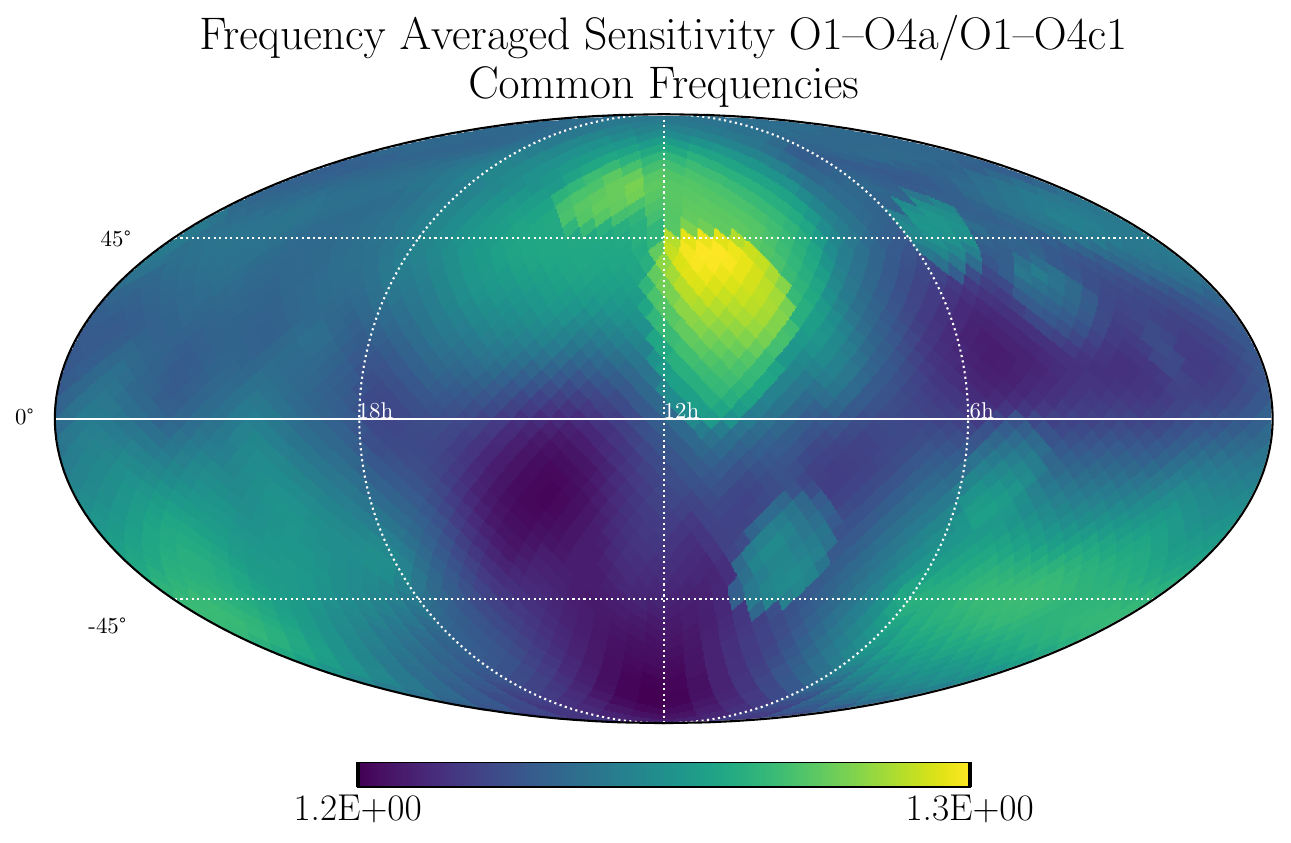}
   \end{minipage}
    \caption{Bayesian sensitivity estimates to effective strain amplitude $h_{\rm eff}$. Left panel: Sky-averaged sensitivity for the O4b--O4c1, \ac{O1}--\ac{O4a}, and \ac{O1}--O4c1 datasets, shown as orange (dotted), blue (dashed) and green (solid) lines, respectively. Right panel: Frequency-averaged sensitivity for the \ac{O1}--O4c1 dataset (top panel) and its ratio to that of the \ac{O1}--\ac{O4a} dataset (bottom panel).
   }
    \label{fig:ASAF_ULplot}
\end{figure*}

We present results from the \ac{ASAF} radiometer search using the O4b--O4c1 dataset, as well as from a combined analysis of data from O1 to O4c1. For the O4b--O4c1 analysis, we employed the standard notch list. In both cases, the data are consistent with the null hypothesis of Gaussian noise, when adopting a global $p$-value detection threshold of 5\%. The observed global $p$-values are 68.7\% for O4b--O4c1 and 15\% for the combined \ac{O1}--O4c1 datasets. The marginal outlier at 92.8125 Hz identified in O4a~\cite{LIGOScientific:2025bkz} was followed up in O4b--O4c1; however, its \ac{SNR} did not increase, despite comparable sensitivity with O4b--O4c1. We therefore discard the possibility that it originates from a persistent \ac{GW} source. We have identified 532 and 543 sub-threshold candidates with the O4b--O4c1 and \ac{O1}--O4c1 datasets. These candidates may be further investigated using dedicated and more sensitive \ac{CW} search pipelines, similar to those applied in \ac{O1}--\ac{O3}~\cite{Knee:2023toa} and \ac{O4a}~\cite{Knee:2026gme}. 

Given the absence of detection, we set constraints on the effective strain amplitude at $95\%$ credible level. A comparison of these \acp{UL} with previous runs is provided in Tab.~\ref{tab:ASAF_UL_woDoppler} and shown in Fig.~\ref{fig:ASAF_ULplot}. \footnote{As in \cite{LIGOScientific:2025bkz}, we present results only in the 20–160 Hz frequency range, since above $\sim$160 Hz, the Doppler shift could cause the signal  frequency to drift beyond a single frequency bin. Doppler corrections are not applied in this work.} When comparing the O4b--O4c1 results with \ac{O1}--\ac{O4a} dataset, the median (mean) improvement is only a factor of 0.97 (1.09). This limited improvement arises because \ac{O4a} dominates the \ac{O1}--\ac{O4a} dataset~\cite{LIGOScientific:2025bkz}, while O4b--O4c1 has a comparable level of sensitivity to \ac{O4a}. In contrast, when comparing \ac{O1}--\ac{O4a} with \ac{O1}--O4c1, the constraints improve by a median (mean) factor of $1.2$ ($1.25$).

\subsection{Targeted-narrowband radiometer search}
\label{sec:nbr_results}
\begin{table*}
\begin{tabular}{c@{\hspace{12pt}}c@{\hspace{12pt}}c@{\hspace{12pt}}c@{\hspace{12pt}}|c@{\hspace{12pt}}c}
\toprule
    {Direction} & {Max SNR}  & {Frequency (Hz)} & {$p$-value (\%)} & {Best UL} ($\times 10^{-26}$)     & {Frequency (Hz)}\\
\midrule
Scorpius X-1    & 4.3 & $361.69$  & 99.8  & 7.4 & $225.72$   \\
SN 1987A        & 4.1 & $976.22$     & 55.1  & 5.9 & $246.81$   \\
Galactic Center & 4.4 & $123.63$   & 44.3  & 6.4 & $461.47$   \\
Terzan 5         & 4.3 & $123.63$   & 55.4   & 6.5 & $297.66$  \\
NGC 6397         & 4.3 & $555.63$    & 27.5  & 6.1 & $251.46$   \\
\bottomrule
\end{tabular}
\caption{Results of the targeted-narrowband radiometer search on the O1--O4c1 combined datasets. We show the maximum SNR with its estimated $p$-value and frequency bin for each search direction. We also give the best 95\% confidence-level \ac{GW} strain \ac{UL}, with the corresponding frequency band, taken as the median of the most sensitive 1-Hz band.}
\label{tab:nbrcombresults}
\end{table*}

For this search, we combined the data from \ac{O1} to O4c1. For each of the selected targets we inspected the SNR-frequency distributions after bin-combination to look for outliers. We show the frequency bins with the highest-\acp{SNR} in \tabref{tab:nbrcombresults}, together with their $p$-values, calculated as explained in \cite{LIGOScientific:2025bkz}.

\begin{figure*}
     \centering
     \includegraphics[width = 0.45\textwidth]{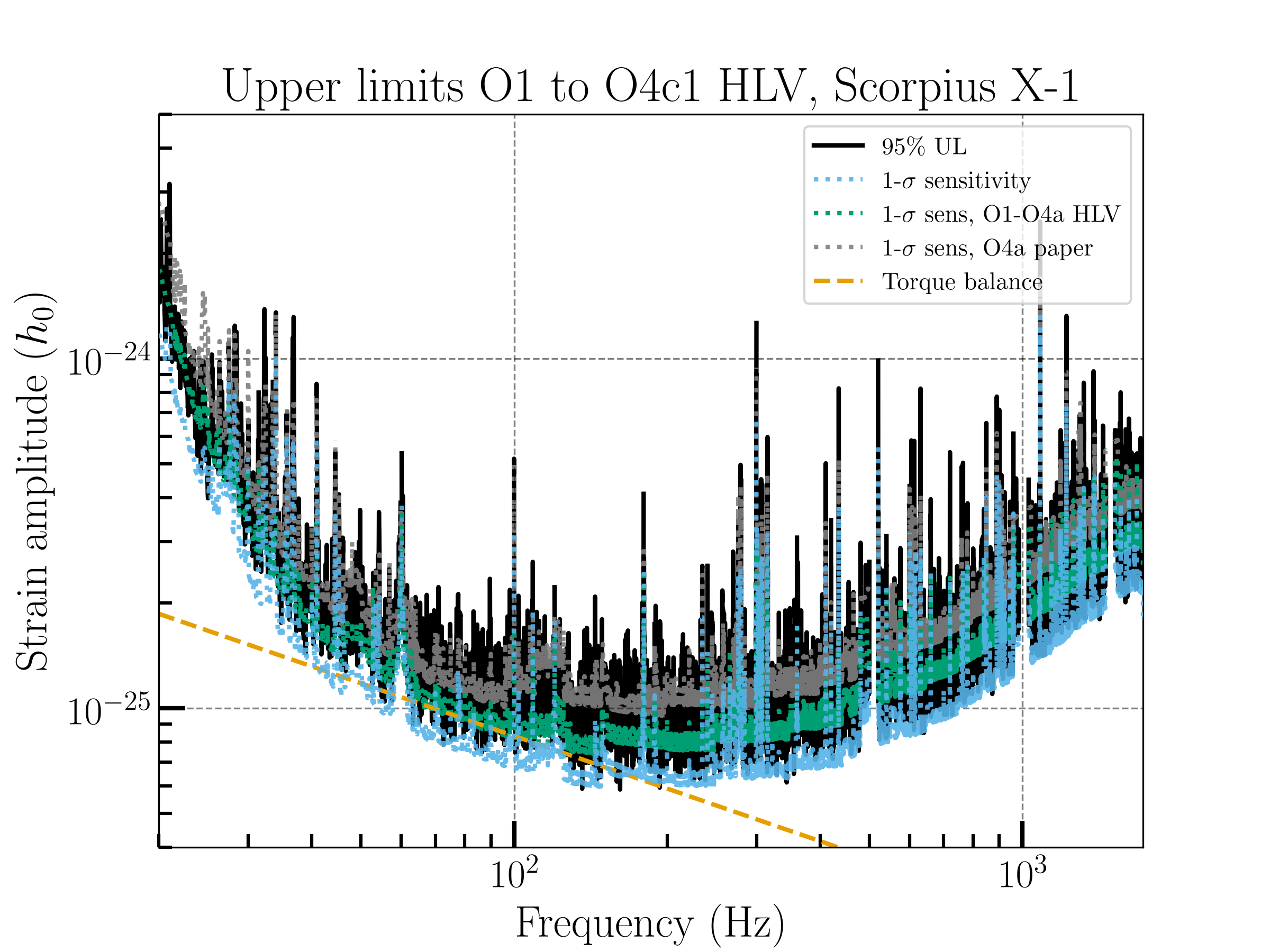}
     \includegraphics[width = 0.45\textwidth]{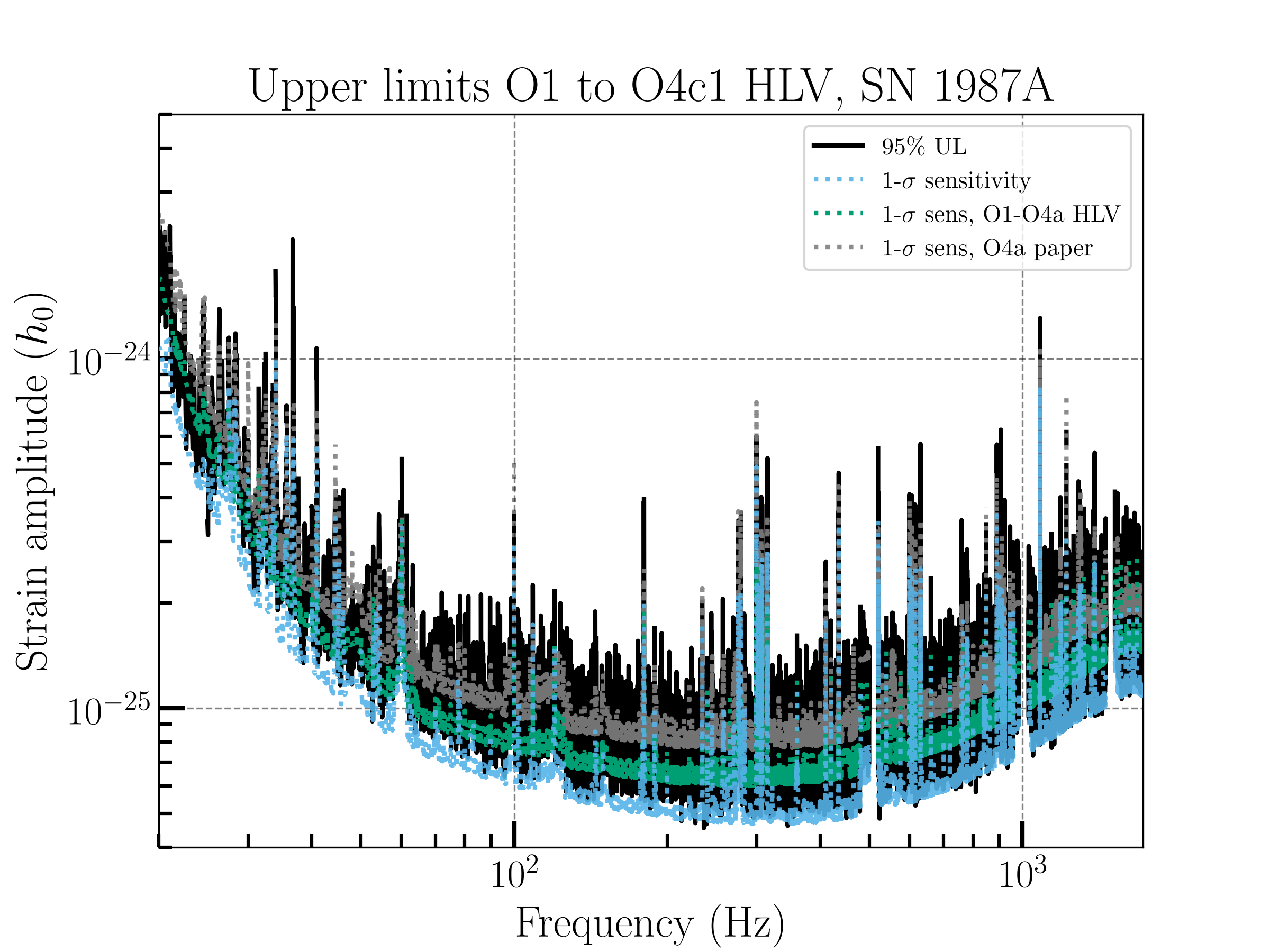}\\
     \includegraphics[width = 0.45\textwidth]{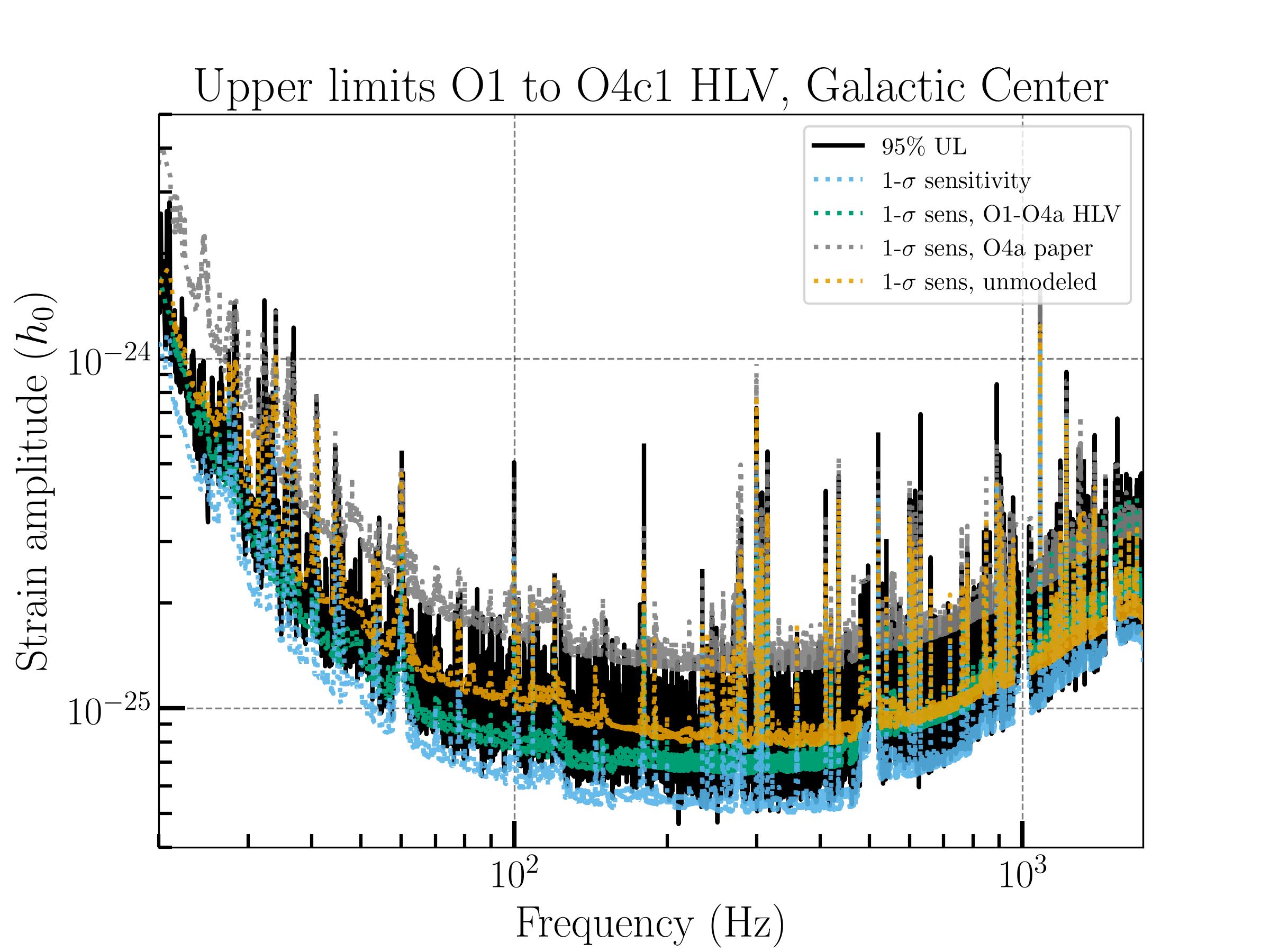}
     \includegraphics[width = 0.45\textwidth]{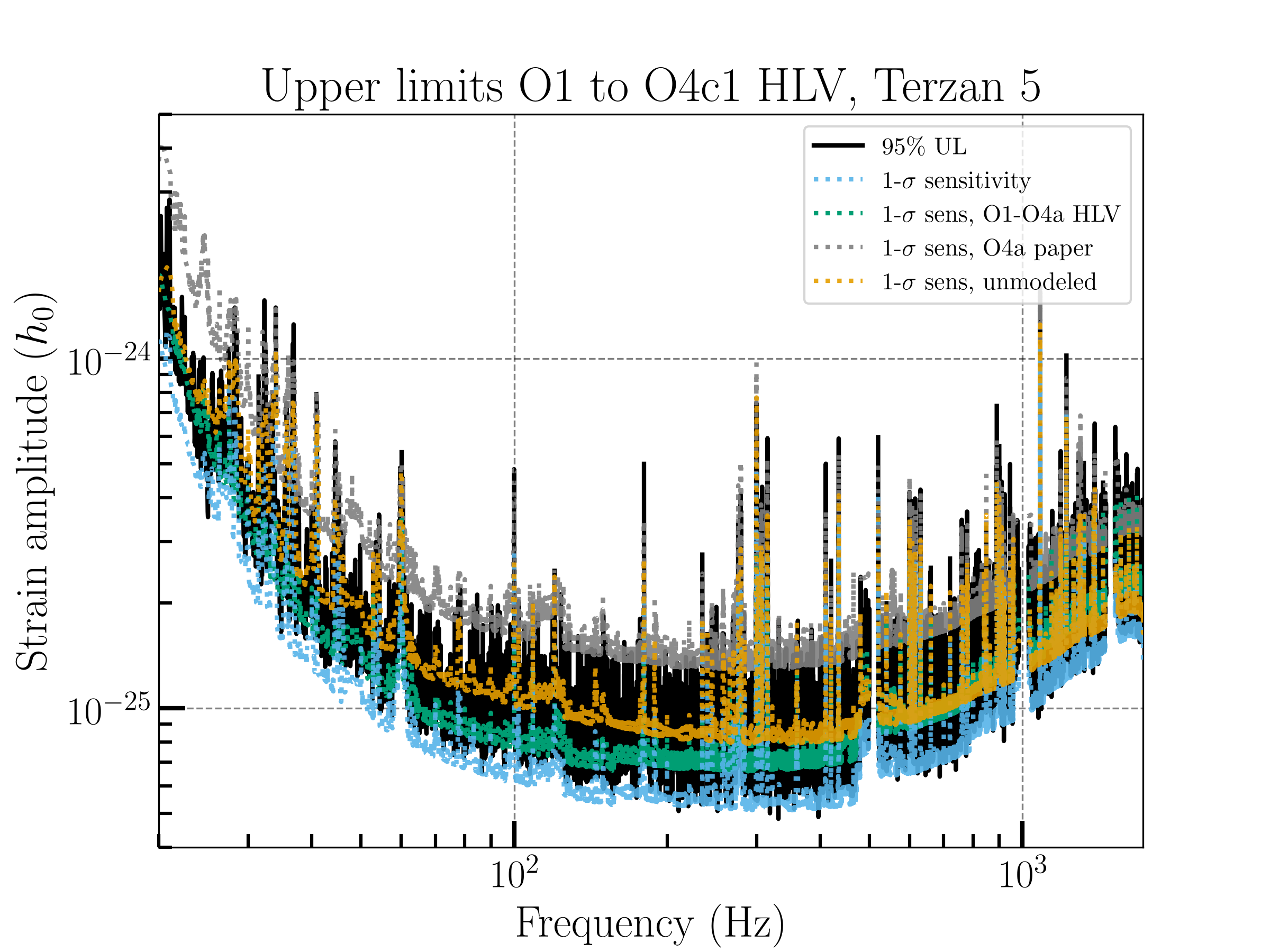}\\
     \includegraphics[width = 0.45\textwidth]{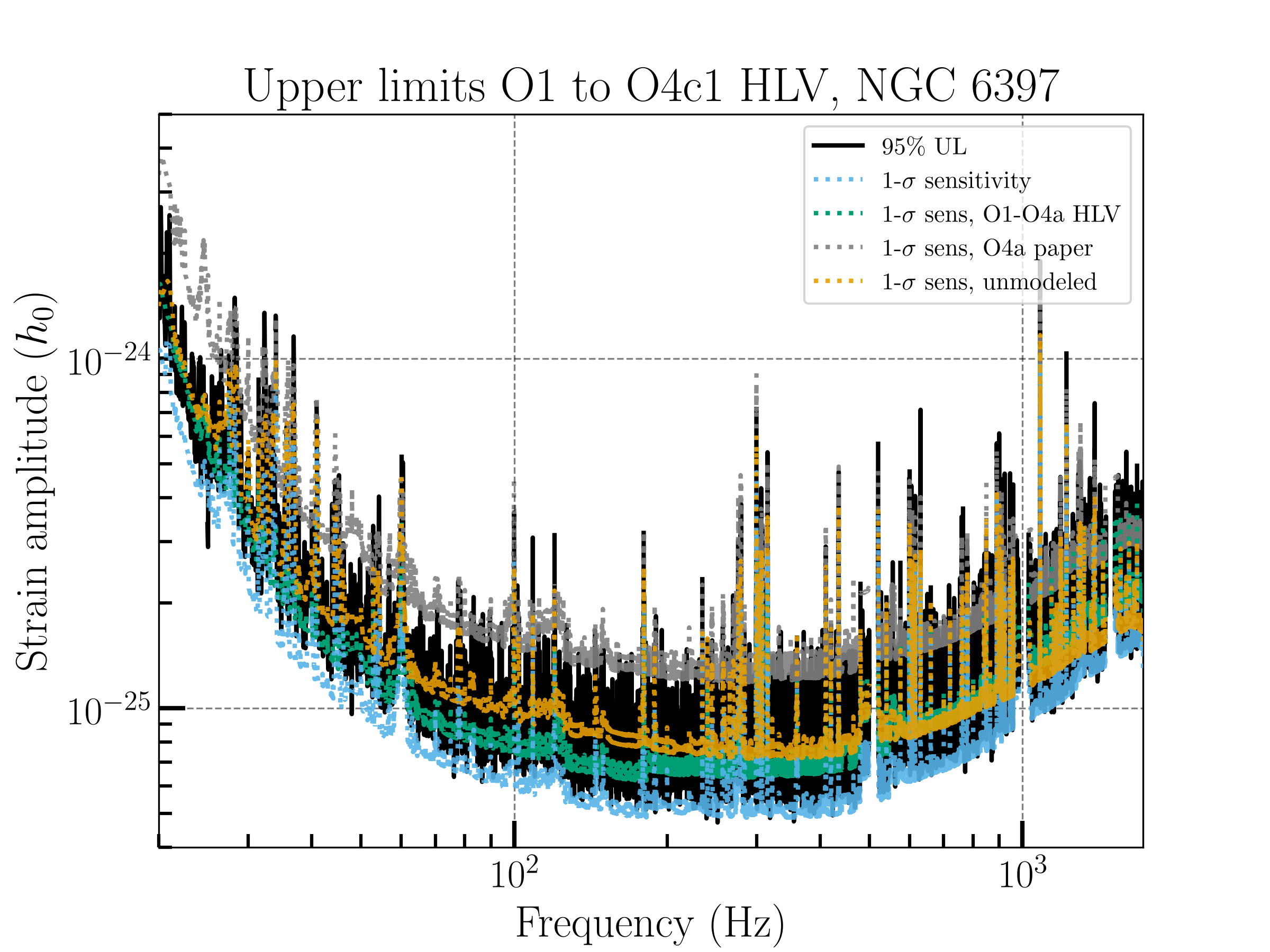}
     \caption{Plots showing the \acp{UL} for the five targets of the \ac{O1}--O4c1 \ac{NBR} search. In each plot, the black solid line shows the Bayesian \acp{UL} set at 95\% confidence level, while the blue dotted line is the $1\sigma$ sensitivity in the hypothesis of no signal. A few other quantities show the improvements in the estimated \acp{UL} compared to previous searches. The gray dotted line shows the $1\sigma$ sensitivity estimation from the \ac{O1}--\ac{O4a} search~\cite{LIGOScientific:2025bkz}; the green one updates the \ac{O1}--\ac{O4a} results with the new search model and with a better estimation of the upper limit ratios, used to obtain the \acp{UL} under the hypothesis of generic polarization; the orange dashed line for the Scorpius X-1 analysis shows that the generic polarization \acp{UL} for the first time are surpassing the torque balance limit; the orange dotted line in the Galactic Center and globular clusters analyses show the $1\sigma$ sensitivity results of the \ac{O1} to O4c1 data combination with unmodeled searches with a fixed bin combination of 12.
     }
     \label{fig:nbrcombul}
 \end{figure*}

We do not find any evidence of persistent narrowband \acp{GW} and there are no outliers to be followed up in the combination of the data from \ac{O1} to O4c1. Following the same method explained in \cite{LIGOScientific:2025bkz}, 95\% confidence \acp{UL} and 1-$\sigma$ sensitivity estimations are set and shown in \figref{fig:nbrcombul}.

In general, a wider bin combination implies higher \acp{UL} due to the propagation of the error when summing several bins together. For the Galactic Center, Terzan 5, and NGC 6397, the new frequency-dependent bin-combination method reduces the number of bins combined at lower frequencies, thereby yielding more stringent \acp{UL}.

The results on the combination of all the datasets from \ac{O1} to O4c1 run are shown in \figref{fig:nbrcombul}. The \acp{UL} obtained are compared with the results of the previous search~\cite{LIGOScientific:2025bkz}, using data up to O4a, with the new bin combination method and the old one. 

The contribution of the new bin combination method, together with the data provided by the second and third part of the O4 run, significantly improved the \acp{UL} produced. The average improvement ranges from a factor of 2 for Scorpius X-1 and SN 1987A to 2.5 for the other targets, which benefit from the revised bin-combination method.

The results presented can also be compared with the most recent \ac{CW} searches. The advantage of the radiometer method to combine several datasets together starts to provide enough statistics to reach the sensitivity estimations of all-sky CW searches available from the analysis of the first part of the O4 run~\cite{LIGOScientific:2026plm,LIGOScientific:2025ouy}. Dedicated CW analyses targeting known sources, using data from O4a~\cite{LIGOScientific:2025kei,LIGOScientific:2026bxu} or O4a--O4b~\cite{LIGOScientific:2026qsb}, still achieve sensitivities up to an order of magnitude better than those obtained here.

Concerning SN 1987A in particular, a bin combination of $N=1$ implies that we compensate for a spin variation of up to three $1/32$\,Hz frequency bins, equivalent, at first order, to a maximum spin-down of $\sim 3.1\times10^{-10}$\,Hz/s. 
An $h_0$ detectable by our search would emit angular momentum implying a spin-down roughly $10^3$ times greater than what we searched \cite{Owen:2022mvu}. Unlike \cite{Owen:2022mvu,LIGOScientific:2026bxu}, we do not cover this range of spin-down values, which is technically challenging. Since the sensitivity of a search is determined more by $f$ than by $df/dt$, our search -- although it could not have detected a signal in this parameter space -- is indicative of the sensitivity that could be attained by an improved search.


A method for combining bins to account for a more realistic parameter space has so far been implemented only for the individual O3 and O4a datasets \cite{Salvadore:2025lba,LIGOScientific:2026bxu}. An extension of this method, able to account for larger spin variations when combining datasets across long observational periods, is under development and will be presented in a forthcoming publication.

\subsection{Broadband radiometer search}
\label{sec:BBR_results}
\begin{table*}
    \begin{tabular}{c@{\hspace{12pt}}c@{\hspace{12pt}}c@{\hspace{12pt}}  c@{\hspace{12pt}}c@{\hspace{12pt}} |c@{\hspace{12pt}}c@{\hspace{12pt}}| c@{\hspace{12pt}}  c@{\hspace{12pt}} }
   \multicolumn{5}{c}{}& \multicolumn{2}{c}{{Max SNR} (\% $p$-value)} & \multicolumn{2}{c}{{UL ranges} $(10^{-8})$} $\mathrm{[erg\, cm^{-2}\, s^{-1}\, Hz^{-1}]}$\\
     \midrule
     &$\alpha$&  & $\Omega_{\rm gw}(f)$ & $\bar{H}(f)$ & HL(O4b--O4c1) &  O1--O4c1 & O1--O4c1 & O1--\ac{O4a} \\
     \midrule 
     &0&			& constant 			&  $\propto f^{-3}$        &  2.3 (55) & 2.0 (80)   & 1.0 -- 3.4 & 1.3 -- 5.0   \\
     &$2/3$& 	& $\propto f^{2/3}$	&  $\propto f^{-7/3}$      &  2.6 (50) & 2.5 (60)  & 0.5 -- 2.0 & 0.6 --  2.9 \\
     &3&			& $\propto f^{3}$	&  constant       		 & 3.8 (18) & 3.7 (26) & 0.006 -- 0.049 & 0.008 -- 0.075  \\
     \bottomrule
   \end{tabular}
\caption{The maximum \ac{SNR} across all sky positions, its estimated $p$-value, and the range of the 95\% \acp{UL} on \ac{GW} energy flux $F_{\alpha, \hat{n}}^{95\%,\,\mathrm{UL}}(25\, {\rm Hz})$ $\mathrm{[erg\, cm^{-2}\, s^{-1}\, Hz^{-1}]}$ set by the \ac{BBR} search by combining the LIGO data from O1 to O4c1 and the Virgo O3 data. The median improvement across the sky compared to limits from the O1--O4a analysis is a factor of 1.3-1.4, depending on $\alpha$. The O1--O4a \acp{UL} have minor differences from those in \cite{LIGOScientific:2025bkz} for the reason explained in the main text.}
\label{tab:BBR_O4_results}
\end{table*}

We present the results of the \ac{BBR} analysis for the O4b--O4c1 dataset and after combining the data from O1 to O4c1. We summarize such results in \tabref{tab:BBR_O4_results}. This search employs the \textit{strict} notch list from Ref. \cite{LIGOScientific:2026mjf} to account for the broadband noise artifacts in the power spectral densities of the detectors. As a consequence, the results including the O4a dataset differ from those presented in Ref. \cite{LIGOScientific:2025bkz}.

\begin{figure*}
     \centering
     \includegraphics[width = \textwidth]{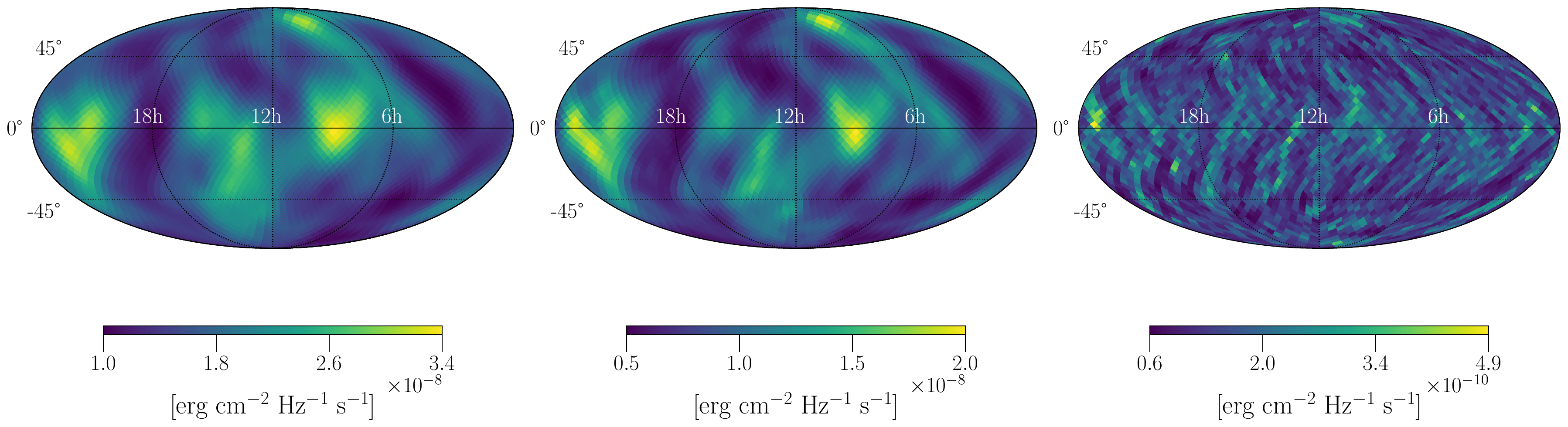}
     \caption{95\% confidence Bayesian \ac{UL} skymaps from a \ac{BBR} search for point-like sources. The maps are presented in the equatorial coordinate system and show UL skymaps of the \ac{GW} energy flux from the combination of all the data from O1 to O4c1 LIGO observing runs and the Virgo O3 data. $\alpha =$ 0, 2/3, and 3 are represented from left to right.
     }
     \label{fig:BBR_O4_ULs}
 \end{figure*}

We find the data are consistent with the noise-only hypothesis; hence, we place \acp{UL} on the \ac{GW} energy flux $F_{\alpha, \hat{n}}(25\, {\rm Hz})$ in CGS units, and we show the final sky maps for the three spectral indexes $\alpha= \{0,\,2/3,\,3\}$ in \figref{fig:BBR_O4_ULs}. When comparing \figref{fig:BBR_O4_ULs} to the revised results from O1 to O4a in \tabref{tab:BBR_O4_results}, we find that the median improvement in \acp{UL} across the sky is a factor of 1.3 for $\alpha = 0$, 1.3 for $\alpha = 2/3$, and 1.4 for $\alpha = 3$, respectively.

\subsection{Spherical harmonics search}
\label{sec:sph_results}

\begin{figure*}
\centering
\includegraphics[width=\textwidth]{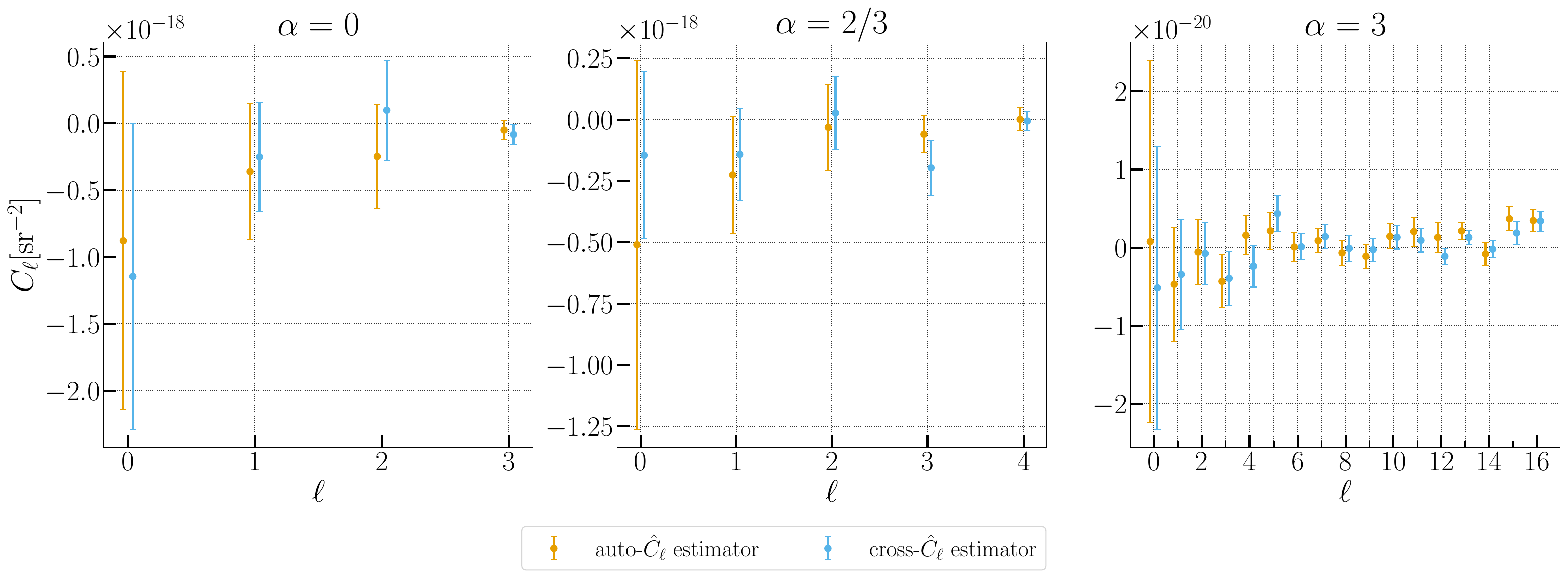}
\caption{$C_\ell$ point estimates using either type of the estimators mentioned above for each power-law spectrum model with
combined O1--O4c1 data.}
\label{fig:Cl_point_estimates}
\end{figure*}
\begin{figure*}
\centering
\includegraphics[width=\textwidth]{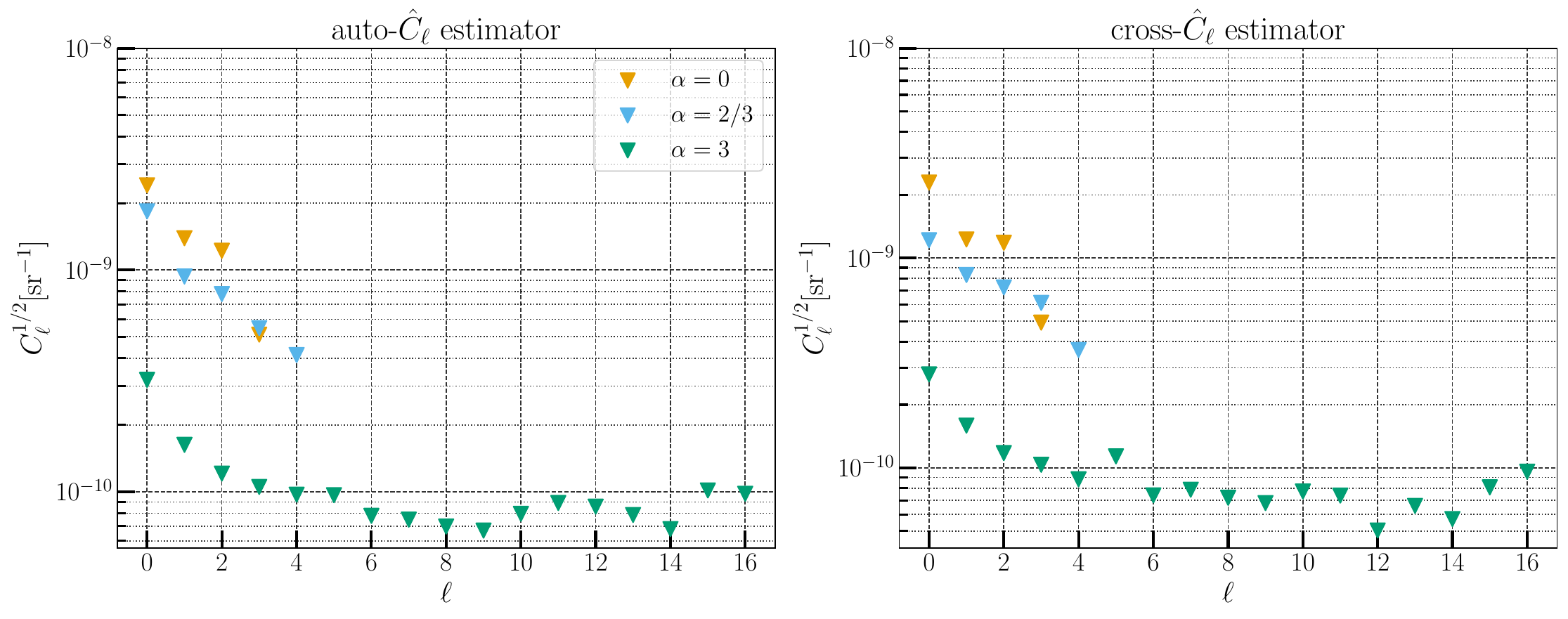}
\caption{95\% ULs on the two $C_\ell$ estimators for different $\alpha$ using combined O1--O4c1 data.}
\label{fig:Cl_limits}
\end{figure*}

We present the results of the \ac{SPH} analysis using the combined O1--O4c1 data and the \textit{strict} notch list. \figref{fig:Cl_point_estimates} shows the auto-$\hat{C}_\ell$ and cross-$\hat{C}_\ell$ point estimates for each power-law spectrum model. Note that the point estimates can take negative values even for the auto-$\hat{C}_\ell$ estimator, due to the subtraction of the bias factor in its computation (see the detailed expression in~\cite{LIGOScientific:2025bkz}), along with noise fluctuations. No $p$-value for any $\phat_{\ell m}$ estimator crosses the local 5\% threshold for $\alpha=0,2/3$, e.g., 36.5\% and 17.7\% for their most significant modes, respectively. For $\alpha=3$, the $p$-values for some of the modes are below the \textit{local} 5\% threshold (0.16\% for the most significant mode), but well above the \textit{global} 5\% threshold, which accounts for the trials factor (289 for $\alpha=3$). The lack of confident evidence of signal detection allows us to place the 95\% \acp{UL} for the corresponding \ac{SPH} modes shown in \figref{fig:Cl_limits}. The uncertainties shown in \figref{fig:Cl_point_estimates} have improved by factors of 1.7--2.1 compared to the previous search, while the \acp{UL} have reduced by median factors of 1.2--1.3.

\begin{figure*}
\centering
\includegraphics[width=0.98\textwidth]{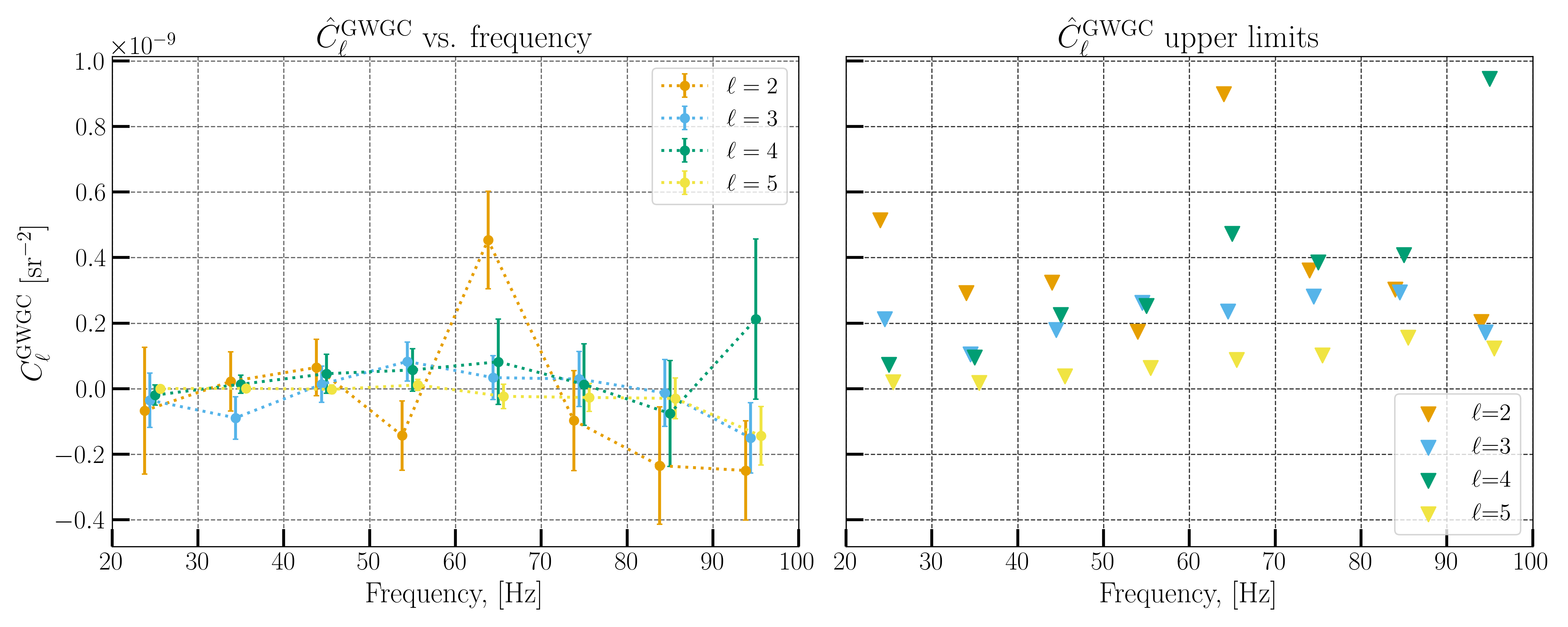}
\caption{Left: The $C_\ell^{\mathrm{GWGC}}$ estimates as a function of frequency bin with $1\sigma$ error bars using combined O3 and O4a--O4c1 and \ac{SDSS} DR16 Data \cite{eBOSS:2019dcv}. Right: The $C_\ell^{\mathrm{GWGC}}$ \ac{UL} for combined O3 and O4a--O4c1 and \ac{SDSS} DR16 Data.}
\label{fig:gwb-em-Cl-estimates-O34abc}
\end{figure*}

We present the results of the \ac{GWB}-\ac{GC} cross-correlation analysis using the combined O3 and O4a--O4c1 datasets (utilizing the \textit{stricter} notch list for O4b--O4c1 data), correlated with the SDSS DR16 dataset. Using the SDSS DR16 spectroscopic catalog, there are 1.7 million galaxies, with redshift range extending to 0.8, covering a third of the sky \cite{eBOSS:2019dcv}. The \ac{GC} data is cleaned following the procedures outlined in \cite{Yang_2023}. \figref{fig:gwb-em-Cl-estimates-O34abc} (left) shows the estimated \ac{GWB}-\ac{GC} cross-power spectrum,  $\hat{C}_\ell^{\mathrm{GWGC}}$, as a function of frequency for $\ell \in \{2,3,4,5\}$ with $1\sigma$ error bars. 

The measurements are consistent with a noise-only result across all frequencies and angular scales considered. No $p$-value for any $\hat{C}_\ell^{\mathrm{GWGC}}$ estimator crossed the local 5\% threshold, with the most significant being 11.3\% in the 90-100 Hz band for $\ell=2$.
Accordingly, we set 95\% \ac{UL}s on the $\hat{C}_\ell^{\mathrm{GWGC}}$, shown in \figref{fig:gwb-em-Cl-estimates-O34abc} (right). These limits are reported for angular scales $\ell \in \{2,3,4,5\}$ over 10 Hz frequency bins spanning 20-100 Hz.

\section{Conclusions}
\label{sec:conclusion}
We find no evidence for GW signals in any of the analyses using data from the \ac{LVK} observing runs from O1 to O4c1. However, each analysis yields the most stringent constraints to date from radiometer based directional searches for persistent \acp{GW}.

For the ASAF radiometer analysis, we observe a median (mean) improvement factor of 0.97 (1.09) in the Bayesian sensitivity estimate of the effective strain amplitude when comparing O4b--O4c1 with \ac{O1}--\ac{O4a}, while reducing the fraction of notched frequency bins from 6.3\% to 0.4\%. Combining data from \ac{O1}--O4c1 further enhances the sensitivity by a median (mean) factor of 1.2 (1.25) relative to \ac{O1}--\ac{O4a}.

For the targeted narrowband radiometer analysis, the inclusion of O4b--O4c1 significantly improves the \acp{UL} throughout the entire frequency range, particularly at higher frequencies, producing limits that are an average factor of 2 to 2.5 lower than those obtained in the O1--O4a search.

In the broadband radiometer analysis, comparison with the first three observing runs shows median improvements across the sky in the \acp{UL} on the GW energy flux by factors of 1.3, 1.3, and 1.4 for $ \alpha = 0,\, 2/3,$ and $3$, respectively.

The uncertainty in the angular power spectrum, $C_{\ell}$, derived from each estimator improves by a factor of 1.7–2.1 compared to the O1--O4a analysis. In addition, the \acp{UL} obtained for each estimator are consistent with the predictions of theoretical models~\cite{LIGOScientific:2025bkz,Jenkins:2018uac,PhysRevLett.122.111101,Cusin:2018rsq,Jenkins:2019uzp,Jenkins:2019nks}. 

For the first time, the \ac{LVK} Collaboration has implemented a search cross-correlating the \ac{GWB} with an EM tracer of structure in the universe. For this first search we used \ac{GC} surveys, following work done in \cite{Yang_2023} with O3 LIGO data. We chose to use the SDSS DR16 galaxy catalog to be comparable with \cite{Yang_2023}, but others - such as GLADE+, DESI, or Euclid - are viable. We set \acp{UL} of the \ac{GWB}-\ac{GC} cross-correlation angular power spectrum between $1.8\times 10^{-11} \text{ sr}^{-2} \text{ and }94 \times 10^{-11}$ sr$^{-2}$ in 10 Hz bins for 20-100 Hz.

Improved detector sensitivity, extended observing runs, and expanded network configurations are expected to bring us closer to identifying potential local anisotropies and previously unknown point-like sources. As upcoming observing runs progress, the continued incorporation of the data, alongside the development and implementation of new analysis methodologies, will enable systematic improvement of the results presented here.

\section*{Acknowledgements}
This material is based upon work supported by NSF's LIGO Laboratory, which is a
major facility fully funded by the National Science Foundation.
The authors also gratefully acknowledge the support of
the Science and Technology Facilities Council (STFC) of the
United Kingdom, the Max-Planck-Society (MPS), and the State of
Niedersachsen/Germany for support of the construction of Advanced LIGO 
and construction and operation of the GEO\,600 detector. 
Additional support for Advanced LIGO was provided by the Australian Research Council.
The authors gratefully acknowledge the Italian Istituto Nazionale di Fisica Nucleare (INFN),  
the French Centre National de la Recherche Scientifique (CNRS) and
the Netherlands Organization for Scientific Research (NWO)
for the construction and operation of the Virgo detector
and the creation and support  of the EGO consortium. 
The authors also gratefully acknowledge research support from these agencies as well as by 
the Council of Scientific and Industrial Research of India, 
the Department of Science and Technology, India,
the Science \& Engineering Research Board (SERB), India,
the Ministry of Human Resource Development, India,
the Spanish Agencia Estatal de Investigaci\'on (AEI),
the Spanish Ministerio de Ciencia, Innovaci\'on y Universidades,
the European Union NextGenerationEU/PRTR (PRTR-C17.I1),
the ICSC - CentroNazionale di Ricerca in High Performance Computing, Big Data
and Quantum Computing, funded by the European Union NextGenerationEU,
the Comunitat Auton\`oma de les Illes Balears through the Conselleria d'Educaci\'o i Universitats,
the Conselleria d'Innovaci\'o, Universitats, Ci\`encia i Societat Digital de la Generalitat Valenciana and
the CERCA Programme Generalitat de Catalunya, Spain,
the Polish National Agency for Academic Exchange,
the National Science Centre of Poland and the European Union - European Regional
Development Fund;
the Foundation for Polish Science (FNP),
the Polish Ministry of Science and Higher Education,
the Swiss National Science Foundation (SNSF),
the Russian Science Foundation,
the European Commission,
the European Social Funds (ESF),
the European Regional Development Funds (ERDF),
the Royal Society, 
the Scottish Funding Council, 
the Scottish Universities Physics Alliance, 
the Hungarian Scientific Research Fund (OTKA),
the French Lyon Institute of Origins (LIO),
the Belgian Fonds de la Recherche Scientifique (FRS-FNRS), 
Actions de Recherche Concert\'ees (ARC) and
Fonds Wetenschappelijk Onderzoek - Vlaanderen (FWO), Belgium,
the Paris \^{I}le-de-France Region, 
the National Research, Development and Innovation Office of Hungary (NKFIH), 
the National Research Foundation of Korea,
the Natural Sciences and Engineering Research Council of Canada (NSERC),
the Canadian Foundation for Innovation (CFI),
the Brazilian Ministry of Science, Technology, and Innovations,
the International Center for Theoretical Physics South American Institute for Fundamental Research (ICTP-SAIFR), 
the Research Grants Council of Hong Kong,
the National Natural Science Foundation of China (NSFC),
the Israel Science Foundation (ISF),
the US-Israel Binational Science Fund (BSF),
the Leverhulme Trust, 
the Research Corporation,
the National Science and Technology Council (NSTC), Taiwan,
the United States Department of Energy,
and
the Kavli Foundation.
The authors gratefully acknowledge the support of the NSF, STFC, INFN and CNRS for provision of computational resources. This work was supported by MEXT,
the JSPS Leading-edge Research Infrastructure Program,
JSPS Grant-in-Aid for Specially Promoted Research 26000005,
JSPS Grant-in-Aid for Scientific Research on Innovative Areas 2402: 24103006,
24103005, and 2905: JP17H06358, JP17H06361 and JP17H06364,
JSPS Core-to-Core Program A.\ Advanced Research Networks,
JSPS Grants-in-Aid for Scientific Research (S) 17H06133, 20H05639 and 26K21721,
JSPS Grant-in-Aid for Transformative Research Areas (A) 26A204: JP26H00407,
the joint research program of the Institute for Cosmic Ray Research,
University of Tokyo,
the National Research Foundation (NRF),
the Computing Infrastructure Project of the Global Science experimental Data hub
Center (GSDC) at KISTI,
the Korea Astronomy and Space Science Institute (KASI),
the Ministry of Science and ICT (MSIT) in Korea,
Academia Sinica (AS),
the AS Grid Center (ASGC) and the National Science and Technology Council (NSTC)
in Taiwan under grants including the Science Vanguard Research Program,
the Advanced Technology Center (ATC) of NAOJ, 
the Mechanical Engineering Center of KEK
and Vietnam National Foundation for Science and Technology Development 
(NAFOSTED) 103.01-2025.147.
\\
\textit{Software}: The software infrastructure used to publish data products onto the GWOSC website made significant use of the IGWN Software Environment \cite{igwn} curated by the LVK to provide a reproducible computing environment built around tools needed for \ac{GW} data analysis. We used numerous software packages such as {\tt NumPy}~\cite{5725236}, {\tt SciPy}~\cite{Virtanen2020}, {\tt PyStoch}~\cite{Ain:2018zvo,Suresh:2020khz}, {\tt pygwb}~\cite{Renzini_2023} and
{\tt matplotlib}~\cite{Hunter:2007} in this work. Some of the results in this article have been derived using the {\tt healpy} and {\tt HEALPix} packages.
\newpage
\bibliography{ref_list}

\end{document}